\newif\ifpdf
\ifx\pdfoutput\undefined
  \pdffalse % we are not running PDFLaTeX
\else
  \pdfoutput=1 % we are running PDFLaTeX
  \pdftrue
\fi

\documentclass[letterpaper,oneside,9pt]{extarticle}

  \ifpdf
    \pdfoutput=1 % we are running pdflatex 
  \fi

\usepackage[letterpaper,noheadfoot,margin=0.8in]{geometry}

\usepackage{graphicx}
\usepackage{calc, xspace, ulem}
\usepackage{amsmath}
\usepackage{amssymb}
\usepackage{ulichicago}
\usepackage{calc}
\usepackage{array}
\usepackage{dblfloatfix}

\usepackage[T1]{fontenc}
\usepackage{textcomp}
\usepackage{times,mathptmx}

\renewcommand{\refname}{REFERENCES}

\newcommand{\gradC}{\ensuremath{^{\circ}\text{C}}\xspace}%

\newcommand{\zehn}[2]{\mbox{\ensuremath{#1 \times 10^{#2}}}\xspace}
\newcommand{\ms}{\ensuremath{\text{m\,s}^{-1}}\xspace}

\newcommand{\mmh}{\ensuremath{\text{mm}\,\text{h}^{-1}}\xspace}%
\newcommand{\mminusdrei}{\ensuremath{\text{m}^{-3}}\xspace}%
\newcommand{\mpunkt}{\quad\text{.}}%
\newcommand{\kgmdrei}{\ensuremath{\text{kg}\,\text{m}^{-3}}\xspace}%
\newcommand{\gmdrei}{\ensuremath{\text{g}\,\text{m}^{-3}}\xspace}%
\newcommand{\cmdrei}{\ensuremath{\text{cm}^{-3}}\xspace}%
\newcommand{\jkg}{\ensuremath{\text{J}\,\text{kg}^{-1}}\xspace}%
\newcommand{\abb}[1]{Figure~\ref{#1}\xspace}%
\newcommand{\ABB}[1]{Figure~\ref{#1}\xspace}%
\newcommand{\abschnitt}[1]{section~\ref{#1}\xspace}

\newcommand{\mytitle}{
    \parbox{\textwidth}{
      \centering\uppercase{\Large
        Towards a Better Representation of High Density Ice Particles
	in a State-of-the-Art Two-Moment Bulk Microphysical Scheme
    }}\\[2mm]
    \begin{center}
    Ulrich Blahak$^{\ast}$\\
    Institut~f{\"u}r Meteorologie~und Klimaforschung,
    Universit{\"a}t~Karlsruhe~/ Forschungszentrum~Karlsruhe
    \end{center}
\vspace*{3mm}
}

\newcommand{\authorfootnote}{%
\renewcommand{\thefootnote}{}%
\protect\footnote{%
  \textit{$^{\ast}$Current affiliation:} %
  Ulrich Blahak, Deutscher Wetterdienst (DWD), %
  Frankfurter Str. 135, 63067 Offenbach, %
  Germany, \mbox{ulrich.blahak@dwd.de}}%
\renewcommand{\thefootnote}{\arabic{footnote}}%
\setcounter{footnote}{\value{footnote}-1}%
}

\begin{document}

\twocolumn[\mytitle]

\section{INTRODUCTION}

\label{sec_intro}

One of the upcoming topics in  cloud  microphysics  is  to  investigate  the
influence of increased  air  pollution  by  anthropogenic  aerosols  on  the
evolution of convective clouds and formation of hail in midlatitude  storms.
In this context, it is of importance that  the  cloud microphysical  scheme  is
able to predict the evolution of hail with a certain degree  of  confidence.
Hail particles may influence the microphysical-dynamical  feedback  and  the
simulated precipitation  efficiency  due  to  their  ability  for  efficient
collision and riming growth and high sedimentation velocity.

Originally\authorfootnote, the 2-moment bulk microphysical scheme  by
\shortciteN{seifert2006a} with the modifications given in
\shortciteN{seifert2006c},  
henceforth called ''bulk scheme'', comprised the 5 hydrometeor  categories  cloud  water,
rain water, cloud ice, snow and  graupel.  It  predicts  the first 2  moments  of  the
underlying particle size distribution with respect to particle mass,  namely  the  number-  and  mass
density,  for  each
of the hydrometeor classes. In  principal, this  enables  a  more  realistic
simulation  of  most cloud  microphysical processes (e.g.,
collision/coalescence, accretion, sedimentation,  evaporation)  compared  to
conventional 1-moment schemes. In contrast to other 2-moment schemes, 
a new detailed parameterization of warm rain processes (autoconversion,
accretion, selfcollection) is applied as well as a very careful treatment of
all other collision processes (solid-solid and liquid-solid). E.g., collision
processes between ice species take into account a variation of the fallspeed for
particles of a given size.
Moreover, the scheme is able to take into
account different aerosol regimes (high-CCN versus low-CCN conditions).

Recently, the Seifert-Beheng-scheme (referred to as two-moment 
scheme in the following) has been revised with respect to a
better representation of high density ice particles like hail. These revisions
are motivated (sections~\ref{sec_hdice} and \ref{sec_previous}) 
and described (section~\ref{sec_improve}) in the following.

\section{\uppercase{Formation of hail particles}}

\label{sec_hdice}

According to the WMO definition, a hailstone is a high-density ice  particle
with a diameter larger than 5~mm. It is known that such particles  originate
preferably in the updraft  regions  of  convective  clouds.  Here,  freezing
raindrops or other dense ice  hydrometeors  might  serve  as  initial  ''hail
embryos'' which subsequently grow by accretion of supercooled water  droplets
(riming) and maintain a rather  high  particle  bulk  density $\rho_b$ during  their
growth, accompanied by a comparatively high particle  fall  speed.  However,
usually such particles cannot grow to large dense hailstones with  sizes  of
up to several cm through riming alone. An  important  mechanism  leading  to
large hail is the recirculation of falling and  probably  partially  melting
hailstones into an adjacent strong updraft with  subsequent  refreezing  and
further  growth  by  riming, leading to the often observed concentrically layered structure
of hail stones.

A further mechanism to create  larger  sized  dense  ice  particles  is  the
conversion of large graupel into a high density particle by  the  so  called
''wet growth''  process.  If  the  graupel  particle  under  consideration  is
located in an environment with large  concentration  of  supercooled  liquid
water, it exhibits a high riming rate and a large release of latent heat  of
freezing. Initially this latent heat is stored within  the  growing  graupel
particle, increases its heat content  and  temperature  and  is  transported
away from the particle  by  turbulent  heat  transfer.  In  a  steady  state
environment the  growing  particle  would  reach  a  steady  temperature  as
equilibrium between latent heat release on  and  heat  flux  away  from  the
particle.  
If  this  temperature  $T_S$  reaches  0\gradC,  no  more  freezing   of
supercooled water can  occur (Schumann-Ludlam limit, e.g.,
\shortciteNPK{young1993}).
Instead,  liquid  water  accumulates  on  the
particle and/or gets soaked into pores and air  inclusions  of  the  growing
particle. Moreover, excess heat now is used to melt  the  ice  core.  It  is
said that the particle has reached the ''wet growth  regime''  and  transforms
into a higher density particle, which eventually may
refreeze  completely  later.  Theoretical  considerations  show
(e.g., \shortciteNPK{dennis1973})  that,  at  given  environmental  supercooled
water content and temperature, particles are in wet  growth  mode  if  their
diameter $D$ exceeds a certain threshold diameter $D_{wg}$. Particles  having  
$D>D_{wg}$ are  in  wet  growth  mode,  smaller  particles  are  not.  Besides  the
increased bulk density, a particle  in  wet  growth  mode  more  efficiently
grows by accretion of ice particles  since  its  sticking  efficiency is near unity
in contrast to lower values for dry particles.

\section{PREVIOUS REPRESENTATION OF HIGH DENSITY ICE PARTICLES}

\label{sec_previous}

\begin{figure*}
\centering
\includegraphics[width=\linewidth*\real{0.8}]{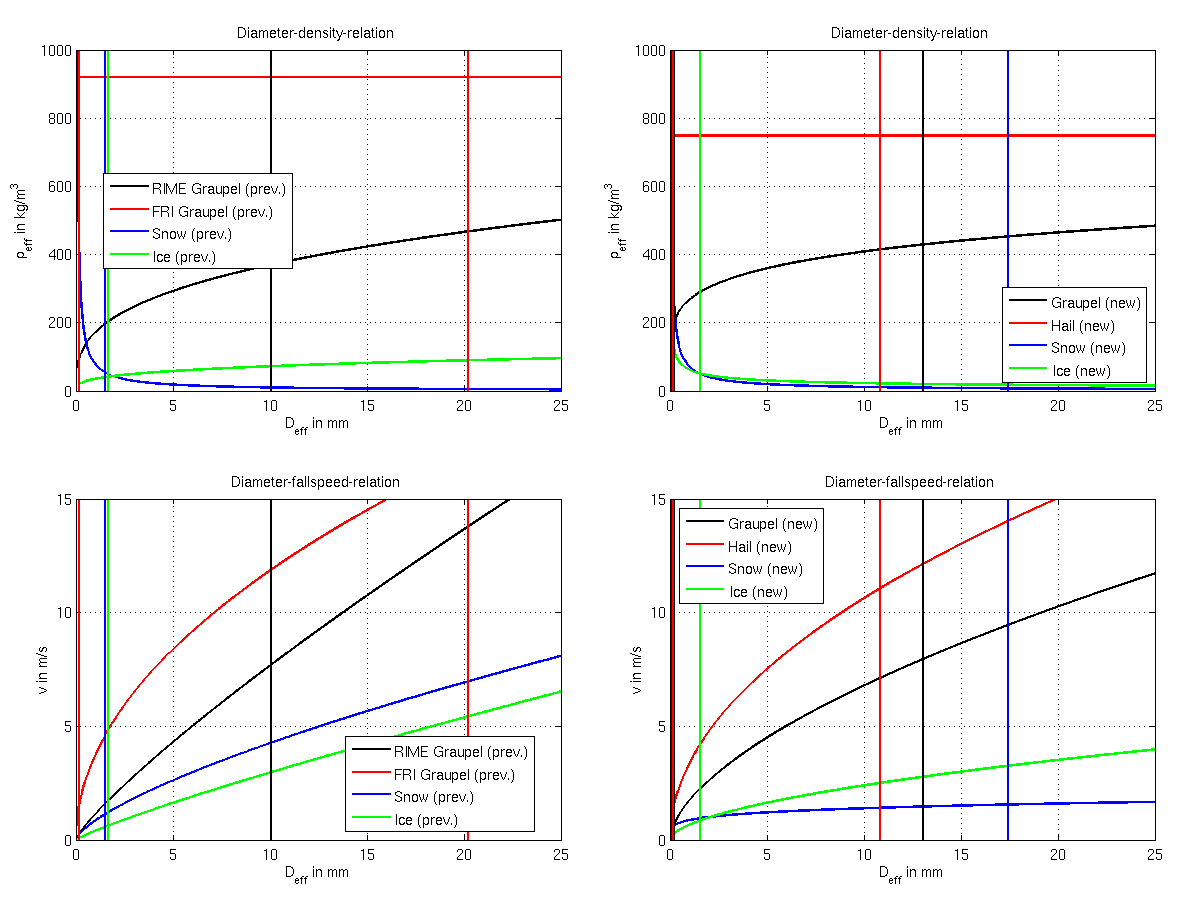}
\caption{\label{fig1} Diameter-density-  and  diameter-fallspeed-relations  for  the   ice
hydrometeor types of the previous version of the bulk scheme  (left  column)
and the new version (right column). Spherical equivalent particle diameter $D$
(denoted by $D_{eff}$ in the figures) is in mm, bulk density~$\rho$  in
\kgmdrei and fallspeed $v$ in~\ms. Vertical lines denote minimum  and  maximum
allowed mean mass diameters $D_M$ (if $D_M$ is outside this  range  at  a  certain
grid box, number density is changed in a way to  clip  $D_M$  to  this  allowed
range).}
%\end{figure*}
%
%\begin{figure*}
\centering
\includegraphics[width=\linewidth*\real{0.8}]{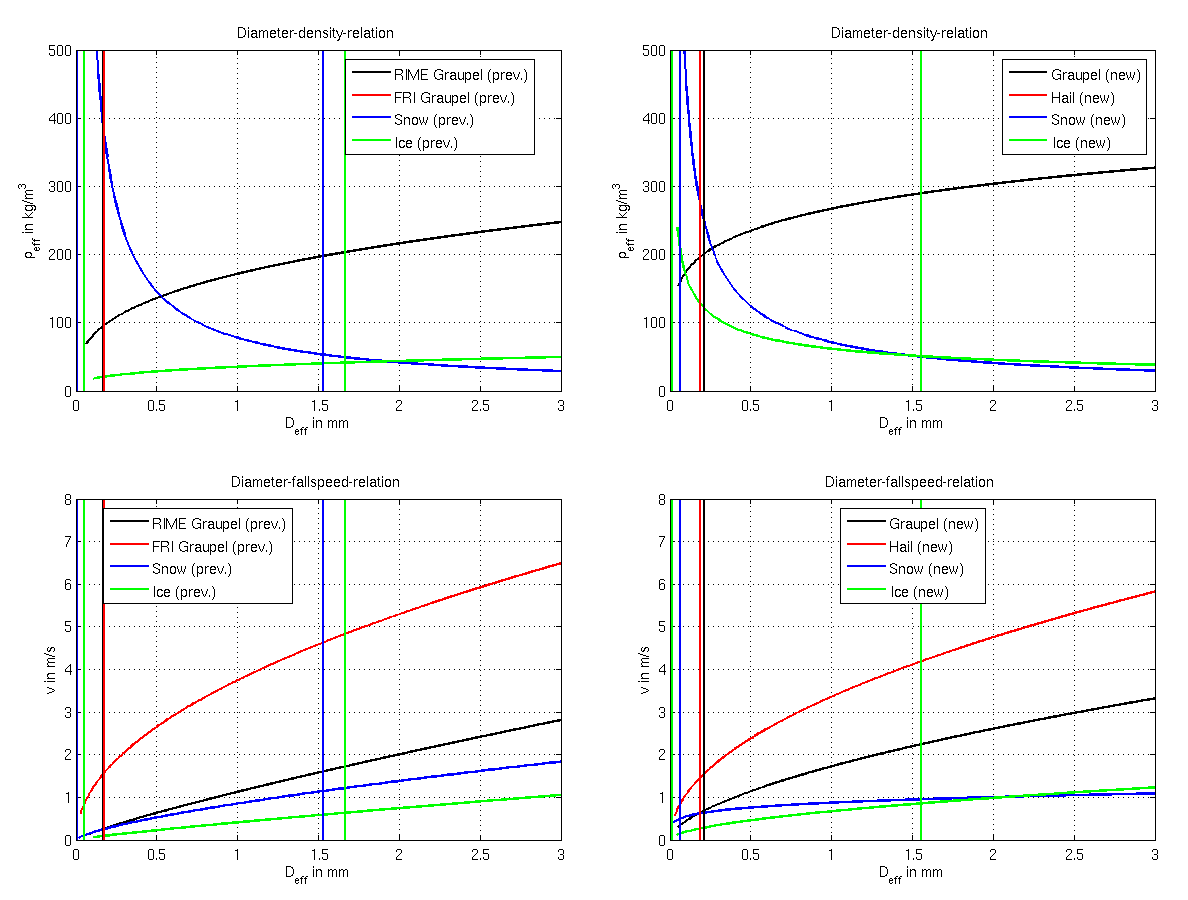}
\caption{\label{fig2} Same as \abb{fig1}, but diameter range zoomed in to
  values smaller than 3~mm.}
\end{figure*}

As mentioned above, the two-moment scheme
in its initial version comprised 5 classes of hydrometeors, namely cloud
drops, rain, cloud ice, snow and graupel. It did not contain  a  hail-like  class  of  high
density particles with a distinctively large fall speed. There was only  the
abovementioned class of graupel particles which exhibited an  ''intermediate''
bulk density and fallspeed. The corresponding size-mass and fallspeed-mass relations are specified in the bulk 
scheme in the usual form of  simple  two-parametric
power laws
\begin{equation}
  \label{glg_powerlaws}
  D\ =\ a_g\,x^{b_g}\qquad,\qquad v\ =\ a_v\,x^{b_v}
\end{equation}
with parameters $a_g$, $b_g$, $a_v$ and $b_v$ and particle mass~$x$.
The above original graupel class was
specified in a way that $\rho(D)$ increased  from
rather small values of 300~\kgmdrei for $D=$~1~mm to about 600~\kgmdrei  at  
$D=$~8~mm. Fallspeed increased from about 1~\ms for $D=$~1~mm to about 8~\ms
at $D=$~8~mm. Graupel was initiated by riming of snow and cloud ice as  well  as  by
freezing of raindrops. This seems inappropriate to realistically  represent
hail. 

As a first step, the graupel class has been  split  into  two  classes
according to its  formation  process.  Graupel  particles  originating  from
riming of  snow and ice were retained in a class of rather low bulk  density
and fallspeed (RIME Graupel), and those particles initiated by  freezing  of
raindrops have  been  put  into  a  graupel  class  with  bulk  density  and
fallspeed resembling solid ice spheres (FRI Graupel). The bulk  density  and
fall speed of these two graupel classes as well as those of snow  and  cloud
ice are depicted in \abb{fig1}, left column (full size range up to $D=$~25~mm)
and \abb{fig2}, left column (zoomed  in  to  small  sizes  up  to  $D=$~3~mm).
Vertical lines represent the minimum and maximum allowed mean mass diameters $D_M$,
\begin{equation}
  \label{glg_dm1}
  D_M\ =\ a_g\,\left(\dfrac{Q}{N}\right)^{b_g}\ =\ \left(\dfrac{6}{\pi\,\rho_b}\,\dfrac{L}{N}\right)^{\dfrac{1}{3}}\mpunkt
\end{equation}
$\rho_b$ denotes bulk density, $Q$ and $N$ are mass- and number densities
of the corresponding hydrometeor species.
FRI-graupel  is  allowed  to  interact  with
other hydrometeors exactly in the same way as the  previous  single  graupel
class, except collisions between the two graupel classes are not  considered
(collision efficiency of 0 assumed). More details can be found in \shortciteN{noppel2006b}.

With the implementation of the FRI-graupel class it was hoped to be able  to
simulate more realistically the commonly higher sedimentation  velocity  and
accretional growth of high density ice  particles,  which  enables  them  to
grow bigger and ''survive''  a  larger  fall  distance  at  temperature  above
freezing. More of these high density particles are expected to ''make it''  to
the ground as compared to the original version of the scheme.

However,  due   to   the   lack   or   imperfection   of   certain   process
parameterizations like melting, shedding of melt water, refreezing of a  wet
particle and wet growth, it was not expected to  reflect  the  processes  of
wet growth and recirculation in a realistic way. Note that the added  higher
density FRI-graupel class has not yet been termed  ''hail''. With this scheme
(henceforth ''previous'' or ''old'' scheme),
a test case has been simulated using the COSMO model of the German
Weather service (DWD), which will be presented in the next section.

\section{\uppercase{Results of the previous two-moment-scheme version ---  identified features and deficiencies}}

\label{sec_resprev}

\begin{figure}
\centering
\includegraphics[width=\linewidth]{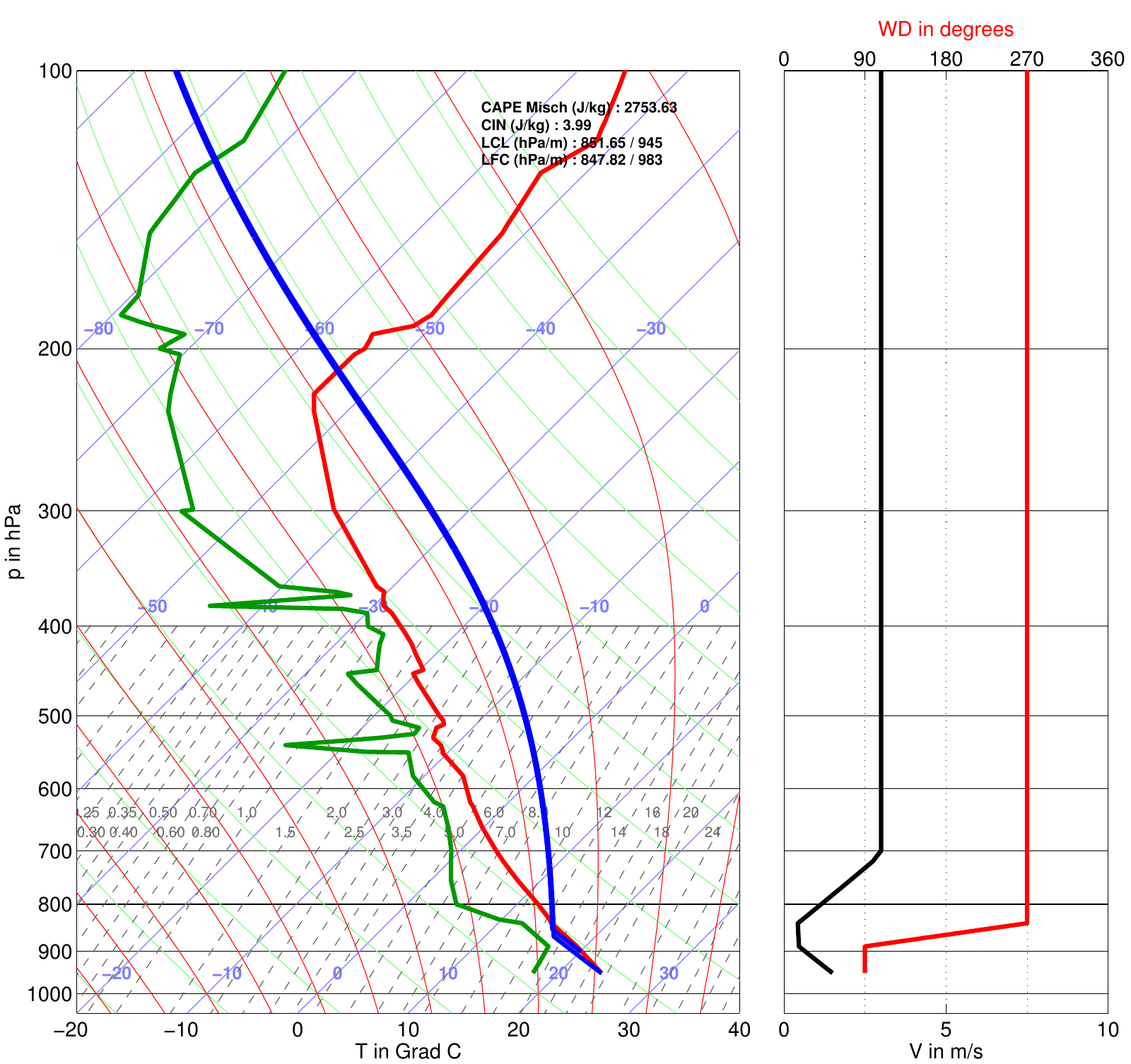}
\caption{\label{fig3} Skew-T / log-p diagram of the initial profiles of temperature~$T$ in \gradC  (red,
left plate), dewpoint $T_d$ in \gradC (green, left plate),  wind  direction  in degrees
(red, right plate) and windspeed in m s-1 (black, right plate)  as  function
of pressure in hPa. Blue lines in the  left  figure:
$T$ of moist adiabatically lifted air parcels, one lifted
from ground level, and one composed of mixed boundary layer air (lowest 100~hPa).}
\end{figure}

\begin{figure*}
\centering
\includegraphics[width=\linewidth*\real{0.8}]{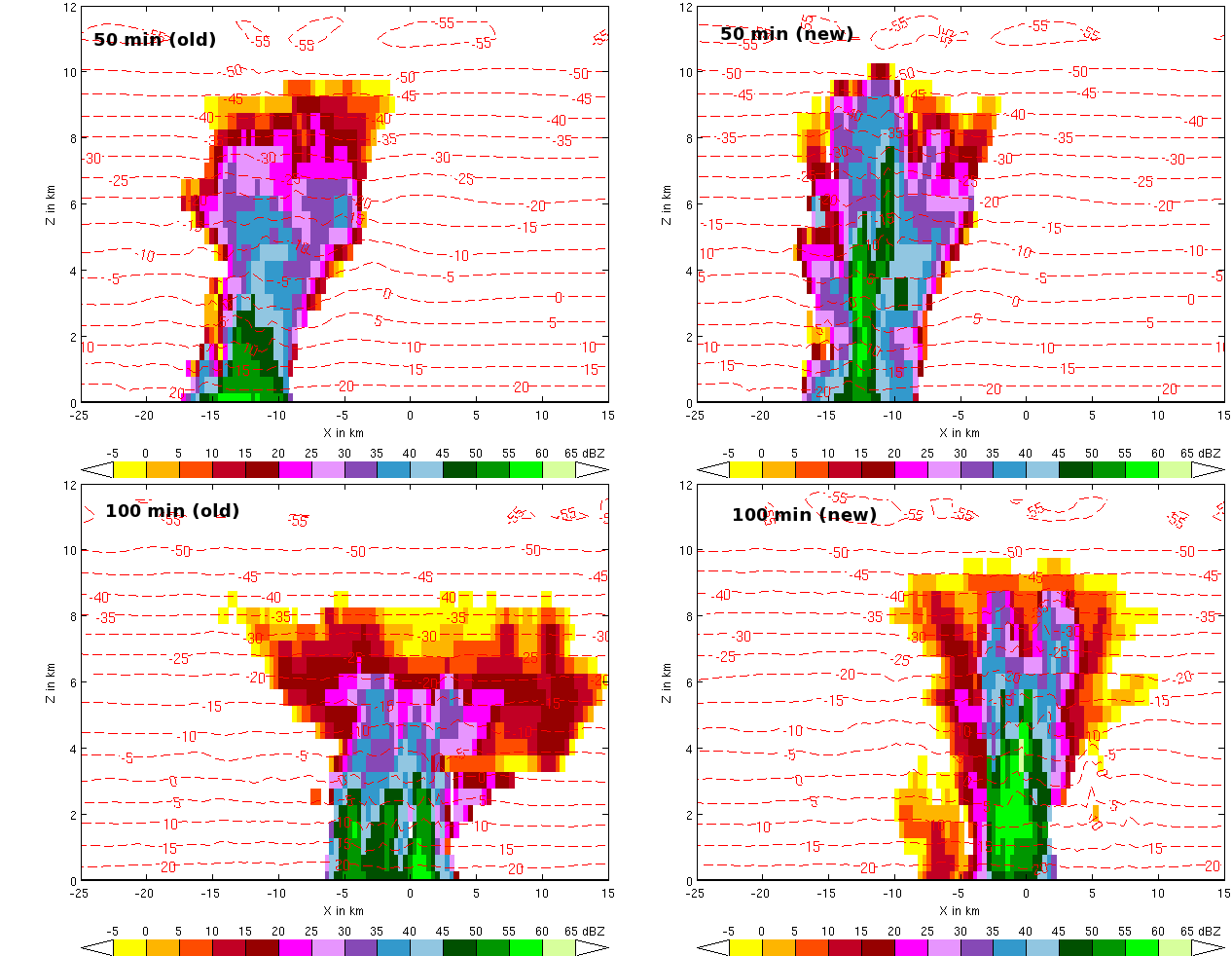}
\caption{\label{fig4} X-Z-cuts of simulated radar reflectivity in dBZ for the high  CCN  case,  after
50~min (top row) and 100~min (bottom  row)  simulation  time,  for  the  old
updated version of the two-moment scheme  (left  column)  and  the  newly  updated
version (right column).}
%\end{figure*}
%
%\begin{figure*}
\centering
\includegraphics[width=\linewidth*\real{0.7},height=\textheight*\real{0.42}]{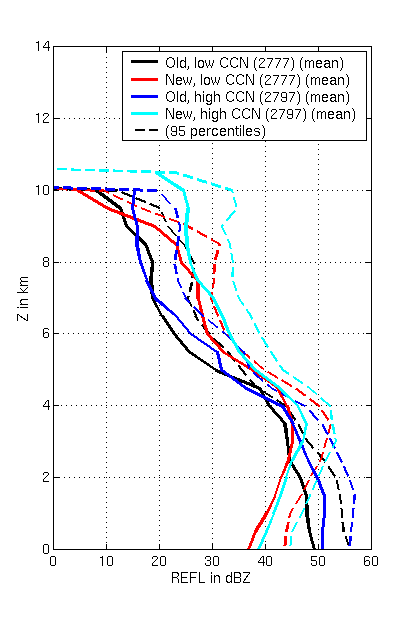}
\caption{\label{fig5} Space-time-average profiles of reflectivity in dBZ as function of
height in km. Averaging has been done in linear space and only gridbox
values with a total $Q$ exceeding \zehn{1}{-6}~\kgmdrei have been included in the
average profile. Solid lines represent the actual average profiles, dashed
lines show the corresponding 95-\%-percentiles. ''Old'' denotes the previous version of the two-moment scheme, ''New''
the updated version. The 4-digit numbers in the legend are internal
book-keeping codes denoting different settings of the scheme.}
\end{figure*}

\begin{figure}[t]
\centering
\includegraphics[width=\linewidth]{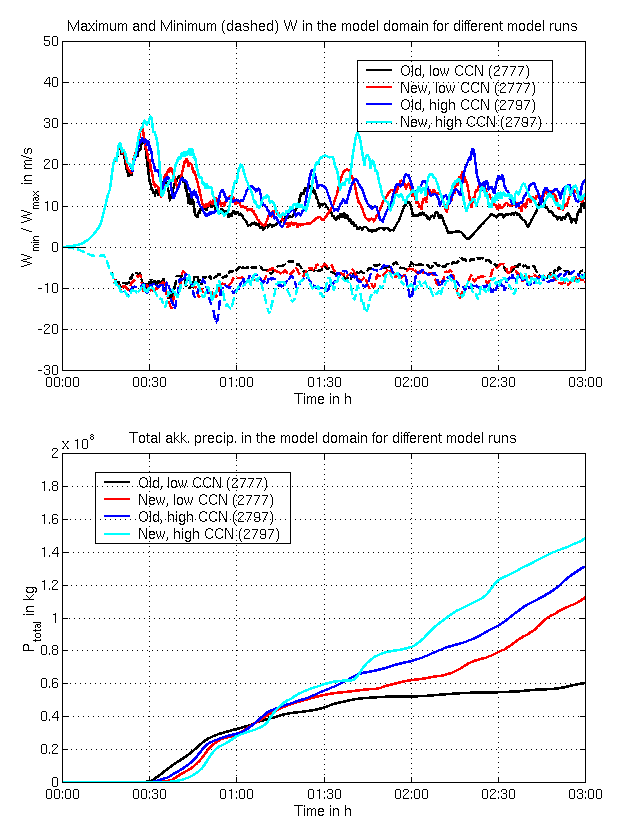}
\caption{\label{fig6} Time series in h of maximum and minimum vertical velocity  $W_{max}$/$W_{min}$
within the model domain in \ms (top) and timeseries of  total  accumulated
precipitation $P_{tot}$ in kg (bottom).  \textbf{Note the factor 10$^\mathbf{8}$  for $\mathbf{P_{tot}}$}
values.}
\end{figure}

The above two-moment-scheme-version with the two splitted graupel classes
has been tested using different idealized  test  cases.  One
of these test cases will be presented  here. Simulations have been carried out
with a test version of the nonhydrostatic, fully compressible COSMO model of the German Weather Service (DWD). The
characteristics of the simulations are:
\begin{itemize}
\item COSMO model version 3.19
\item Two-dimensional setup (X-Z-plane)
\item $\Delta X =$~350~m, $\Delta Z=$~125~m, 485 grid points in X-direction, 176 vertical
  levels
\item Timestep of 3~s, simulation up to 3~h
\item Idealized initial and (fixed) lateral boundary  conditions:  profiles  of
  temperature, moisture and wind speed as depicted in \abb{fig3}.  For  these
  profiles, CAPE is about 2800~\jkg. These profiles have been synthesized
  from a sounding of 28/06/2006 near the city of Stuttgart, Germany (occurence
  of a strong  hail storm) and nearby  surface  observations  of
  temperature and dewpoint at the ground. Wind profile idealized adapted
  to the two-dimensional setup (i.e., $v = 0$)
\item Initiation of a convective  cell  by  constantly  heating  a  bubble-like
  volume in the boundary layer during 15~min, leading to formation  of  a  multicellular  type  storm
  system, beginning after about 25 min into the simulation.
\item Nucleation of cloud droplets: look-up table for  the  initial
  cloud number concentration as a function of vertical velocity and aerosol
  properties by \shortciteN{segal2006a}
\item Concerning ambient aerosol conditions, two cases: 1)
  low  initial   cloud   droplet   number
  concentration of about 100~\cmdrei (''low CCN'' case) and 2)
  large number concentration of about 1100~\cmdrei (''high CCN'' case).
\end{itemize}

In this paper, our studies on the properties of the
two-moment scheme in the context of convective cloud simulations 
solely relie on the comparison of simulated radar
reflectivity
fields with commonly observed properties of  the  reflectivity  profile  for
convective  storms  in  a  qualitative  way. Radar reflectivity has been
calculated from the modeled hydrometeor fields by
methods described in \shortciteN{blahak2007r}.

\begin{figure*}
\centering
\includegraphics[width=\linewidth*\real{0.8},height=\textheight*\real{0.42}]{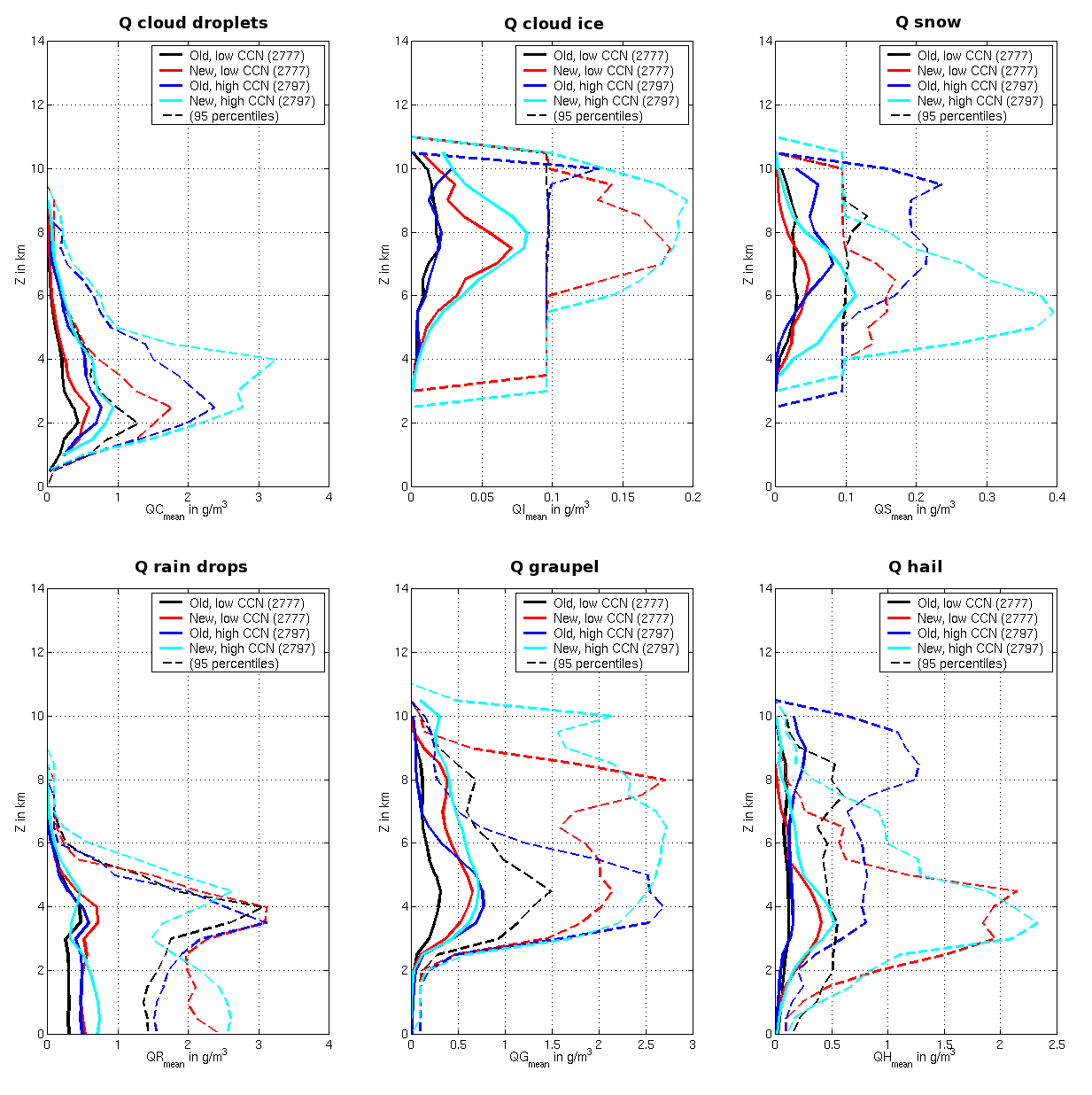}
\caption{\label{fig7} Space-time-average vertical profiles of hydrometeor mass contents $Q_x$
in \gmdrei of the 6 hydrometeor categories ($x\in\{c,r,i,s,g,h\}$, one plot  for  each  category)  as
function of height in km.  Averaged  profiles include
only those grid points with $Q_x$ exceeding \zehn{1}{-6}~\kgmdrei. Different colors denote the different  model
runs (see legends of the plots). Solid lines are the  actual  mean  profiles
and dashed lines denote the 95-\%-percentiles.}
%\end{figure*}
%\begin{figure*}
\centering
\includegraphics[width=\linewidth*\real{0.8},height=\textheight*\real{0.42}]{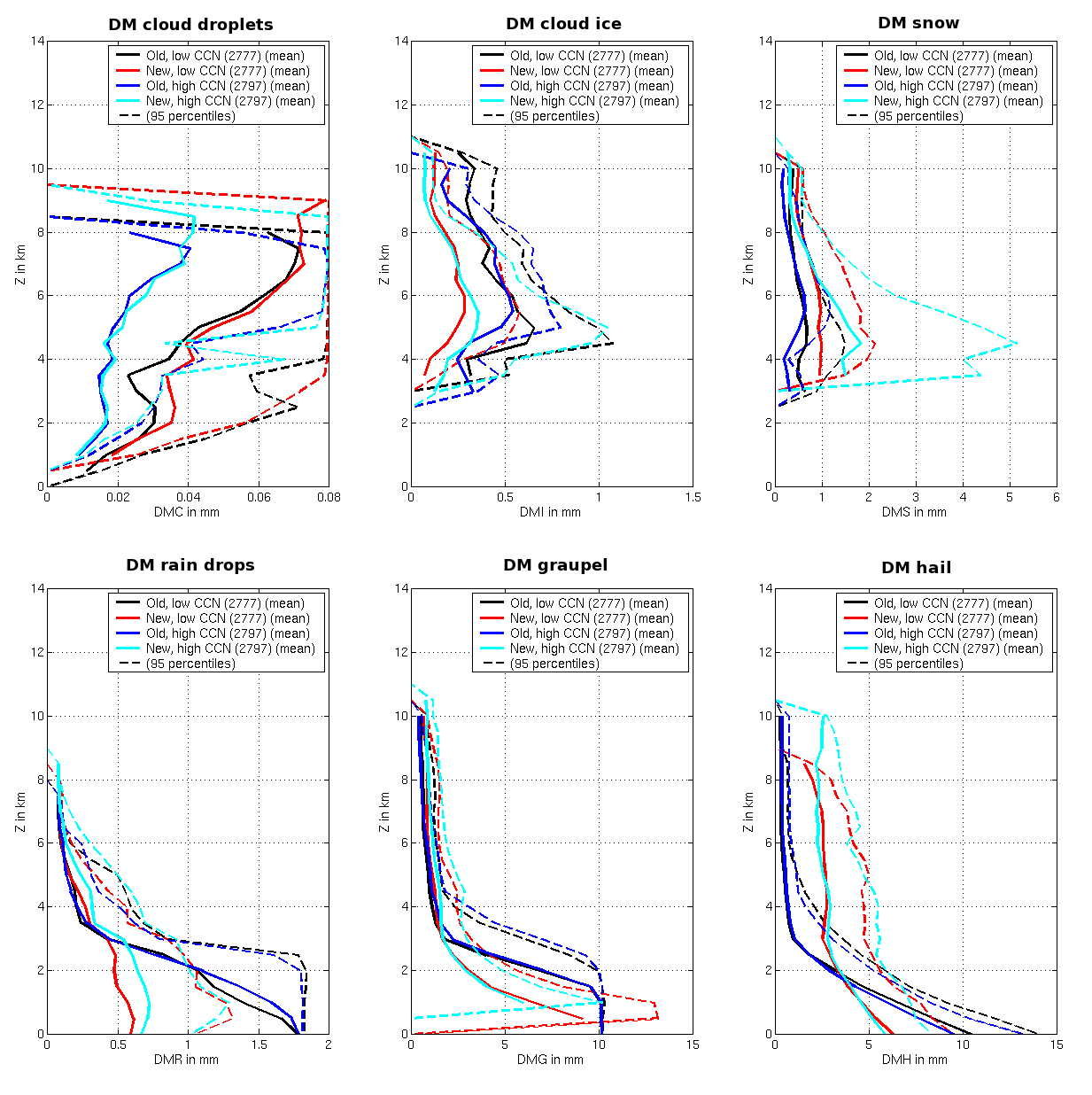}
\caption{\label{fig8} Same as \abb{fig7} but for the mean mass  diameter  $D_M$.  Only  grid  box
values with $Q_x >$ \zehn{1}{-6}~\kgmdrei and $N_x >$ 1~\mminusdrei
included in the mean profiles and the percentiles.}
\end{figure*}

Referring to the simulations described above, \abb{fig4} depicts  X-Z-cuts  of
simulated radar reflectivity along with isolines of temperature in \gradC  after
50~min (upper row) and 100~min (lower row). For now, it is referred only  to
the left column which contains results obtained with the previous two-moment
model version (n the right side,
results are shown after the further  changes mentioned in the introduction (''new''), which
will be described later).  These  reflectivity  cuts  (''old'')  show  a  very
typical feature which was observed in all  simulations  performed  with  the
''old'' updated version: a very abrupt jump in  reflectivity  from  very  high
values below the melting level ($>$~50~dBZ) to rather low values above  
($<$~40~dBZ at $Z=$ 8~km). But radar observations of storms often show zones of  high
reflectivity (typically $>$~50~dBZ and more) which reach up to heights of
10 km and above in  midlatitude  regions.  These  are  commonly called ''reflectivity
cores'' and are probably connected to the presence of large ice particles
(graupel and hail). This reflectivity deficit above the freezing level is
consistently observed in all our other studies and is considered as a
systematic behaviour of the 2-moment scheme.

To investigate the reflectivity profile in  an  average  sense,  conditional
space-time-average profiles of  reflectivity  have  been  computed  for  the
above simulations, i.e., horizontal averages over all grid boxes with $Q$ 
exceeding a threshold of \zehn{1}{-6}~\kgmdrei. This reflects  the  average
reflectivity where hydrometeors are present and rules out the influence  of
horizontal cloud extension as compared to horizontal domain averages.  \abb{fig5}
shows these profiles (blue and black solid lines for the ''old'' version),
along with 95-\%-percentiles to indicate also the extremes of the space-time
distribution of gridpoint values. It is obvious that the abovementioned
jump in reflectivity (see blue and black solid line) at  the  melting  level
is observed not only for single timesteps but  on  average  for  the  entire
simulations.

It has to be mentioned that updraft speeds are rather low for the  presented
simulations and  barely  reach  up  to  15~\ms at  later  times  of  the
simulation (see the upper part of \abb{fig6}, blue  curve  for  the  high  CCN
case). The maximum updraft speed may be  viewed  as  an  indication  of  the
overall vigorousness of vertical air motions within the storm, and may  be
a proxy for the amount of supercooled water and hail embryos present in  the
ice region, which initiate  and  support  the  growth  of  large  particles.
However, the apparently too low reflectivity in  the  ice  region  has  been
consistently obtained also for other simulations with higher updraft speeds.

As deeper analyses show, the explanation is, that
just too many small particles are present so that riming growth of individual
particles is limited by competition for the available supercooled water.
To illustrate this, mass  densities
$Q$, number  densities $N$ and mean diameters $D_M$ of the different
hydrometeor classes are presented in the following.  Again,
conditional space-time-averaged vertical profiles of $Q$  and
$D_M$ are utilized, i.e., horizontal averages over all grid boxes with  $Q$  and  $N$  exceeding
thresholds of \zehn{1}{-6}~\kgmdrei and 1~\mminusdrei, which shows the  average  mass  density
and size of hydrometeors where hydrometeors are present. 
These profiles for the above simulations are depicted in \abb{fig7}  ($Q$)  and  \ref{fig8}  ($D_M$)  for  all  6
hydrometeor categories. Again, for now the  focus  is  on  the  curves  with
label ''old''  (black  and  blue).  Solid  lines  are  the  space-time-average
profiles  and  dashed  lines  show   the   corresponding   95-\%-percentiles.

The following observations are drawn from these profiles:
\begin{itemize}
\item RIME-graupel and FRI-graupel particles (labeled as  ''hail'')  may  be  too
  small, and, since $Q$ seems realistic, number  concentrations  may  be  too
  large.
\item  Strong  increase  of  $D_M$  of  evaporating  rain  towards   the   ground,
  contributing to the sharp reflectivity jump near the melting layer.
\item Strong increase of $D_M$ of melting ice particles towards the  ground,  also
  contributing to the reflectivity jump.
\end{itemize}
These observations lead to major  changes  to  the  two-moment  scheme  which  are
discussed in the next section.

\section{\uppercase{Improving representation of ice phase processes}}

\label{sec_improve}

\begin{figure}[t]
\centering
\includegraphics[width=\linewidth]{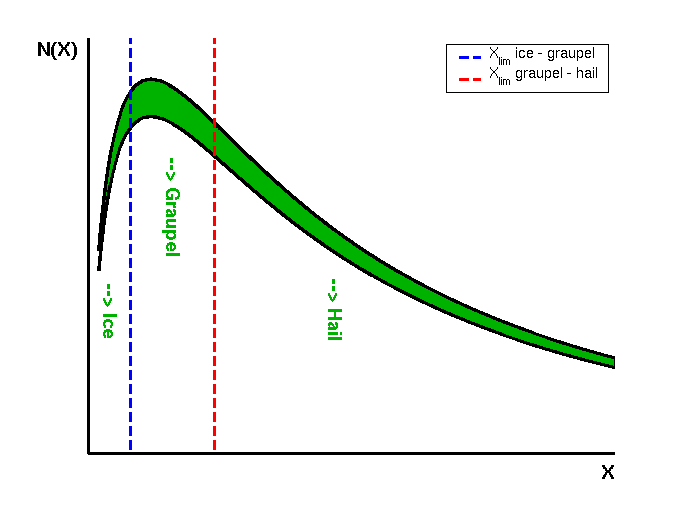}
\caption{\label{fig9} Schematic diagram of spectral partitioning of freezing raindrops.
See text for explanation.}
\end{figure}

Motivated by the results presented in the last section, several modifications and
extentions to the two-moment scheme have been made.
These may be summarized as follows:

\vspace*{0.5em}

  1) Particles of the same as well as of different  ice  species  compete  for
  available supercooled water,  therefore,  measures  have  been  taken  to
  decrease number concentration and  (hopefully)  increase  particle  size.
  These have been mainly  changes  to  the  mass-size-  and  mass-velocity-
  relations of ice, snow, and RIME-graupel. The previously discussed Figures~\ref{fig1}
  and \ref{fig2} show a comparison of the previous (left column) and new  (right
  column) bulk-density-size-relations (upper figures) and  fallspeed-size-relations
  (lower figures) for all hydrometeor types. Main changes are:\\
  (a) increased (spherical equivalent) bulk  density  of  small  cloud  ice
  particles  causing  a  decreased  collision  cross  section  and   riming
  (decreased ice-to-graupel conversion)\\
  (b) Increased bulk density and fall speed  of  small  graupel  (increased
  riming of single particles)

\vspace*{0.5em}

  2) Change with respect to  the  unrealistic  behavior  of  $D_M$
  of rain: time rate of change of rain number concentration during
  evaporation  now  diagnosed  based  on  the  assumption  of   mean   size
  conservation during evaporation, as  is  done  in  other  schemes  
  (e.g, \shortciteNPK{khairoutdinov2000}). The  previously
  used parameterization of evaporative number  concentration  tendency  had
  proven to be inappropriate.

\begin{figure}[t]
\centering
\includegraphics[width=\linewidth]{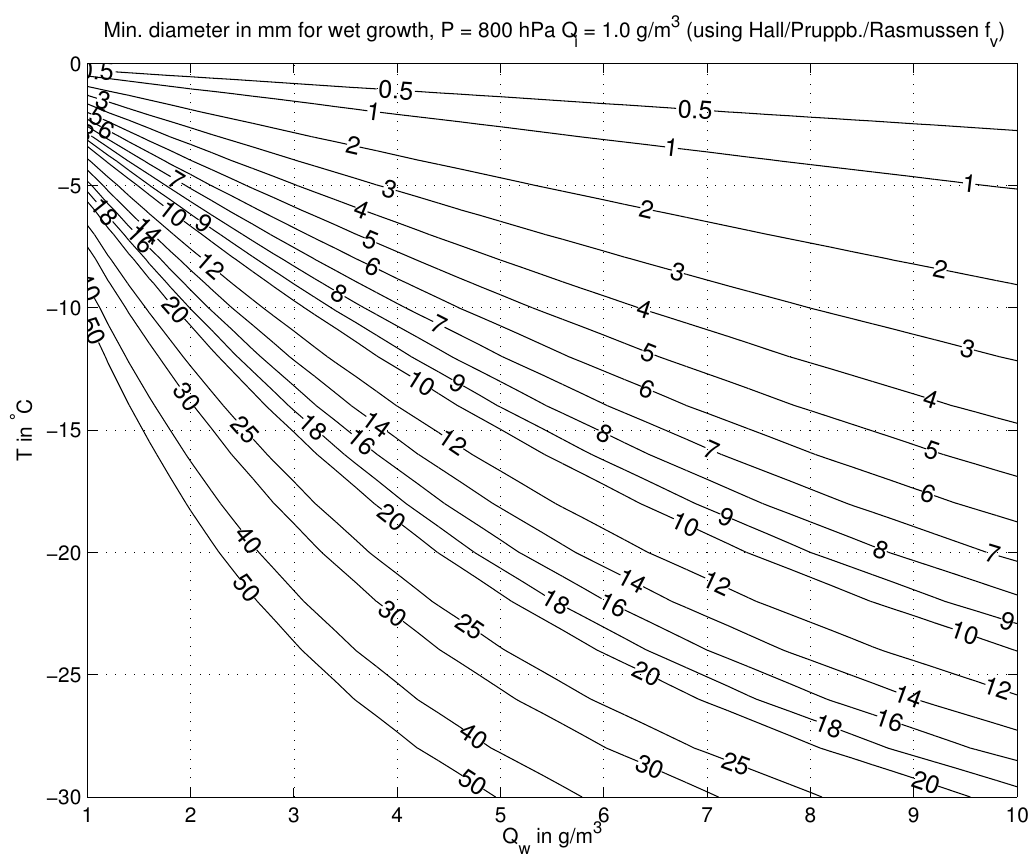}
\caption{\label{fig10} Dividing diameter $D_{wg}$ for wet growth regime in mm
  for  the  updated graupel category,  as  function  of $T$ in \gradC, supercooled liquid  water  content $Q_w$  in
\gmdrei and for an ice particle  content  $Q_i=$ 1~\gmdrei.  Graupel  particles
having $D > D_{wg}$ are in wet growth  mode.  A  pressure  of  800 hPa  has  been
assumed here.}
\end{figure}

\vspace*{0.5em}

3) Moreover, thoughts about the outcome of freezing rain have been stimulated. 
Does every  freezing  raindrop,  ''small''
or ''large'', serve as an embryo for a high density ice particle?  Considering
that in a convective updraft ice hydrometeors also  grow  quite  efficiently
by depositional growth, mostly on the expense of supercooled cloud  droplets
(Bergeron-Findeisen-process), and if the conceptual model holds true that  a
very small initial ice particle may  grow  by  deposition  into  a  branched
shape with lots of air inclusions inbetween (lower  bulk  density  and  fall
speed), then it does seem inappropriate to treat every freezing raindrop  as
a solid ice sphere. Rather,  the  idea  is  now  to  split  the  outcome  of
freezing rain into ice, to lower- and to higher density graupel, according to raindrop size.  This
is now parameterized by a spectral partitioning approach: 
the rate of change of mass- and number concentration of  raindrops
is computed  as  before  by  integration  of  a  mass  (or  size)  dependent
stochastic freezing probability over  the  (diagnosed)  gamma-type  raindrop
mass distribution. Since the freezing probability is mass dependent,  it  is
possible to split this integration  into  different  parts
according to threshold masses/sizes. Then, number and mass concentration  of
freezing raindrops in the size range from 0 to a first threshold size  (say,
$D=$ 0.5~mm) are assigned to cloud ice particles.  From  there  to  a  second
threshold size, freezing drops  are  transferred  to  RIME  graupel  (larger
initial ice particles do not attain as much air inclusions  by  depositional
growth and retain a larger bulk density). Only those droplets  with  a  size
larger than this second threshold freeze into the FRI  graupel  category.  A
simple schematic sketch of  this  approach  can  be  found  in  \abb{fig9}:  the
sketched graph depicts the initial  rain  mass  distribution  at  a  certain
gridpoint, diagnosed from rain $N_r$ and $Q_r$. The green area is  the  part  of  it
which freezes during one timestep. The part of  the  green  area  with  mass
smaller than the blue dashed threshold is converted to cloud ice,  the  part
between blue and red to RIME  graupel  and  the  remainder  to  FRI  graupel
(''hail'').

\begin{figure*}
\centering
\includegraphics[width=\linewidth*\real{0.8}]{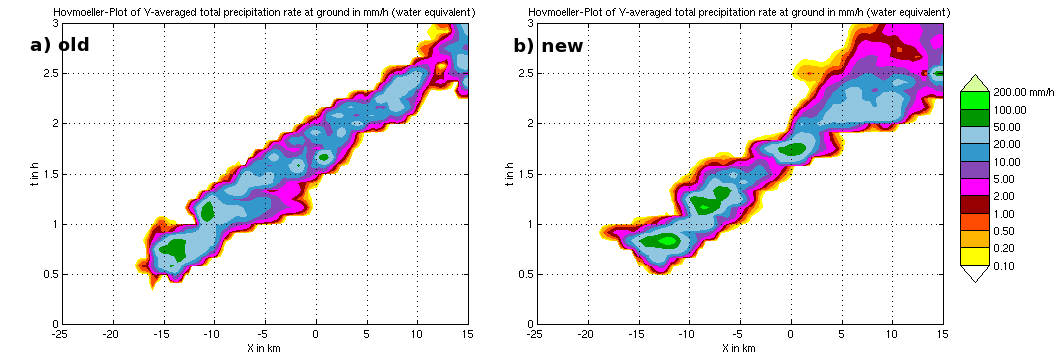}
\caption{\label{fig11} Hovmoeller-diagram of total precipitation intensity  at  ground  in
\mmh as function of X in km and time in h, for  the  high  CCN  case.  Previous
verson of the two-moment scheme (left plate) and new version (right  plate).  Time
runs from bottom to top.}
%\end{figure*}
%\begin{figure*}
\centering
\includegraphics[width=\linewidth*\real{0.8}]{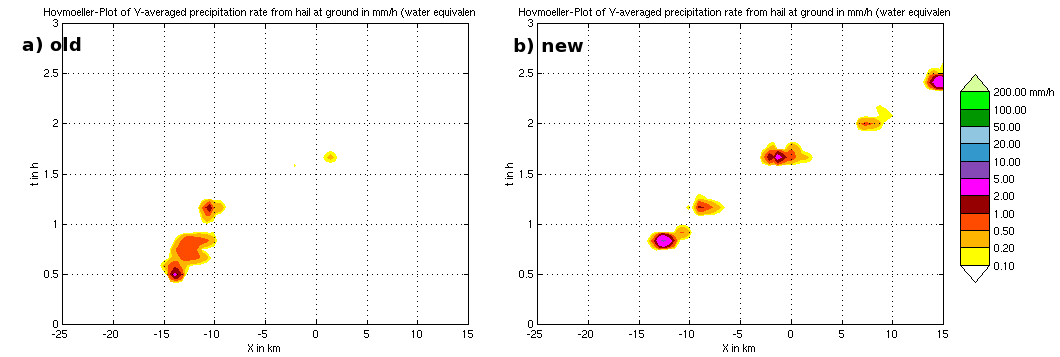}
\caption{\label{fig12} Same as \abb{fig11}, but for the hail only intensity at ground in \mmh.}
\end{figure*}

This technique seems to be beneficial in that it leads to larger  mean  size
of  FRI  graupel,  which  resembles  better  the  size  aspect  of  the  WMO
definition of hail. Therefore the name ''FRI graupel'' is  changed  to  ''hail''
in the following to indicate the now  included  size  aspect.  Consequently,
''RIME graupel'' looses its ''RIME'' suffix.
This new  freezing  approach  proofed  to  be  beneficial   in
considerably increasing hail  and  graupel  sizes  aloft  and  in  a  better
resemblance of the frequently observed reflectivity cores.

% However,  there  remain  issues  for  criticism  concerning   the   spectral
% partitioning approach, e.g., by  the  fact  that  at  each  time  step,  the
% diagnosed mass distribution is assumed to be  gamma  shaped,  while  at  the
% timestep before, the gamma  shape  may  have  been  distorted  by  the  mass
% dependent  freezing  process.  This  may   lead   to   artificial   spectral
% rearrangement  (artificial  spectral  fluxes  with  respect  to   the   mass
% coordinate) which has to be explored in the future.

\vspace*{0.5em}

4) To further increase the hail-likeness of the hail  category,  the  mechanism
of  conversion  of  graupel  to  hail  by  wetgrowth  of  graupel  has  been
implemented (see section~\ref{sec_hdice} for a description  of  the  physical  mechanism).
The implementation is based on the calculation of $D_{wg}$ (Schumann-Ludlam-limit)
by means of
the heat budget equation of  individual  high
density  ice  particles,  written  as  equation  for  the  particle's   core
temperature $T_s$, as given  by,  e.g.,   \shortciteN{dennis1973}  and
\shortciteN{nelson1983}, as well as on ventilation coefficients  by  Rasmussen,
Pruppacher and Hall (\shortciteNPK{pruppacher1997}).  This  equation  predicts  the  time
evolution of TS under the  influence  of  latent  heat  release  by  riming,
collection of other ice particles  and  turbulent  heat  exchange  with  the
surrounding air. Important parameters are ambient temperature $T$, particle
diameter, mass and fallspeed, as well as surrounding (supercooled) liquid  water
content and ''accretable''  ice  content.  Solving  for  a  steady  state  and
setting $T_s=$ 0\gradC leads to an equation for the dividing  diameter  $D_{wg}$  for
wet growth (see \abschnitt{sec_hdice}). $D_{wg}$ depends on $T$ and pressure $p$ (because of  the
fallspeed dependence of the accretion rate),  on  supercooled  liquid  water
content and to a minor extent on the ''accretable''  ice-  and  snow  content.
\abb{fig10} shows isolines of $D_{wg}$ for the updated  graupel  class as 
function  of $T$  and  environmental  supercooled
water content $Q_w$. It is valid for $p=$ 800~hPa  and  an  ice
content $Q_i=$ 1~\gmdrei. It can be seen that $D_{wg}$ increases with decreasing $Q_w$
and $T$. For $Q_w=$ 4~\gmdrei and $T=$ -10\gradC, $D_{wg}$ equals 7~mm. $D_{wg}$ as  a  function
of the abovementioned 4 parameters is stored in a lookup table which  covers
the relevant range of  atmospheric conditions.

Parameterization of wet growth conversion from graupel to hail is  again based  on
a spectral partitioning approach, as for the abovementioned partitioning  of
freezing rain drops. For each grid  box  and  at  each  time  step,  DWG  is
diagnosed using a precalculated lookup table, and based  on  this  threshold
and if graupel  is  present,  the  part  of  the  (diagnosed)  graupel  size
distribution exceeding the threshold, or more specifically, mass and  number
concentration contained therein, are converted into hail.  This  constitutes
a further source for large hail particles. 

5) To address the issue of strongly increasing mean diameters of melting ice
particles towards the ground, the time  rate  of  change  of  number  concentration
during melting is now diagnosed also in a way that  mean  size  of  the  ice
species is preserved. Similar parameterization issues as compared to treatment
rain number concentration during evaporation have been responsible for the
apparently wrong behaviour.
The above solution, however, is only  regarded  as  an  intermediate
practical solution, until a better way has been  found,  probably  based  on
the explicit prediction of the melted fraction in conjunction with a  proper
shedding parameterization for large graupel and hail particles.

\vspace*{1.0em}

The version of the bulk scheme which comprises  all  abovementioned  changes
will be called the ''updated version''.  The  overall  effect  of  these
changes is depicted in Figures~\ref{fig4} to \ref{fig8}, \ref{fig11} and \ref{fig12}: \abb{fig4} shows  X-Z-cuts  of
simulated radar reflectivity after 50~min and 100~min (high CCN case)  for
the previous (''old'') and  updated  version  (''new'')  of  the two-moment
scheme. \ABB{fig6} compares timeseries of maximum and minimum vertical  velocity
in the model domain and total  accumulated  precipitation.  Also  shown  are
conditional space-time-averaged vertical profiles of simulated  reflectivity
(\abb{fig5}), of hydrometeor mass densities (\abb{fig7})  and  mean  mass  diameters
(\abb{fig8}). Finally, precipitation rate at the surface as function of time  is
presented as Hovmoeller-Plots in \abb{fig11} (overall  precipitation  rate)  and
\abb{fig12} (hail only).

Observations and results can be summarized as follows:
\begin{itemize}
\item After changes to the scheme: now we get bigger hail particles aloft.  The
  main effect is  caused  by  introduction  of   spectral  partitioning  in
  raindrop  freezing  parameterization.  The  graupel  mean  size  is  only
  marginally larger.
\item Parameterization of graupel-to-hail conversion due to  implementation  of
  wet growth acts as further source for large hail particles.
\item More hail reaches the ground due to increased size and fallspeed.
\item Due to the presence of larger hail  aloft,  now  reflectivity  cores  are
  simulated more realistically.
\item Vertical profiles of mean particle size $D_M$ are more plausible since now
  $D_M$ of rain, graupel and hail does not increase as much towards the ground
  as before.
\item Increased precipitation in both the low-CCN and high-CCN
  cases. Interestingly, the high-CCN clouds overall produce more precipitation in this
  case due to longer cloud lifetime. The reason for the longer lifetime has
  yet to be determined and may either be due to stronger secondary cell
  generation by stronger coldpools (stronger evaporation of smaller raindrops)
  or due to enhanced latent-heat-of-freezing-release due to less active warm
  rain processes.
\end{itemize}
For an even more realistic parameterization  of  hail,  one  would  need  to
incorporate a parameterization of shedding along with the prediction of  the
liquid water fraction for the hail category.  This  would  enable  a  better
parameterization of melting and refreezing, important for the  recirculation
process, and also would improve the calculation of radar reflectivity.

\section{CONCLUSIONS}

\label{sec_concl}

The two-moment bulk microphysical scheme of
\shortciteN{seifert2006a} including an additional particle category of high
density (FRI-)graupel particles (\shortciteNPK{noppel2006b}) has
been qualitatively assessed concerning the simulated reflectivity structure in
convective clouds. It has been found that especially the often observed high
reflectivity values in the upper central part of active convecitve clouds,
forming the socalled reflectivity
cores, cannot be adequately simulated by this version of the scheme. Rather, a
systematic feature of the simulated reflectivity field is a distinct jumplike drop from
reflectivites below to above the freezing region. As analyses of the mean
particle sizes (defined as the ratio $Q/N$ transferred to an equivalent diameter) show, this is behaviour is
due to very small particles in both graupel categories (dominating particles
in convective updrafts), associated by very
high number concentration. In this case, particle size is the dominating factor
contributing to reflectivity.

Therefore, the parameters of size-mass- and velocity-mass-relations of all ice categories have
been changed in a way that less RIME-graupel particles initiate by riming, which
then can grow bigger by further riming because there is less competition for the available
supercooled water. In addition, the initiation of high density FRI-Graupel by
freezing of raindrops has been changed. Before, all freezing raindrops were
converted to FRI-graupel. Now only particles exceeding a certain size
threshold initiate to FRI-graupel, all others are converted either to cloud
ice (very small raindrops) or to RIME-graupel. Again, this leads to fewer but
larger particles. Further, to render the FRI-graupel more ''hail-like'', the conversion of RIME-
to FRI-graupel by the socalled wet-growth process has been
implemented. RIME-graupel will be called ''hail'' from now on.
However, for a realistic simulation of certain hail formation
processes (e.g., melting~$\rightarrow$ recirculation~$\rightarrow$
refreezing), better treatment of melting and shedding is needed, probably
including the prediction of the water fraction of melting particles.

All these measures lead to a more realistic simulation of high reflectivity
values in the upper part of convective clouds, and there is also an increase
of the precipitation efficiency due to stronger sedimentation of the now
larger graupel and hail. However, the arguments leading to the model changes
are mostly based on qualitative and sometimes intuitive ''backwards guessing''
from common radar observations, due to lack of proper in situ observations
of particle properties within strong convective updrafts. Further verification
by real case studies and comparison to a detailed bin microphysics model
(Hebrew University Cloud Model) is currently under way.

\bibliography{ulidb}

\begin{thebibliography}{10}
\expandafter\ifx\csname natexlab\endcsname\relax\def\natexlab#1{#1}\fi
\expandafter\ifx\csname url\endcsname\relax
  \def\url#1{\texttt{#1}}\fi
\expandafter\ifx\csname urlprefix\endcsname\relax\def\urlprefix{URL }\fi
\expandafter\ifx\csname selectlanguage\endcsname\relax
  \def\selectlanguage#1{\relax}\fi

\bibitem[\protect\citeauthoryear{Blahak}{Blahak}{2007}]{blahak2007r}
Blahak, U., 2007: {RADAR\_MIE\_LM} and {RADAR\_MIELIB} --- calculation of radar
  reflectivity from model output, \textit{Internal report, Inst. f. Meteor. and
  Climate research, University/ Research Center Karlsruhe}, available on
  request, 167~p.

\bibitem[\protect\citeauthoryear{Dennis and Musil}{Dennis and
  Musil}{1973}]{dennis1973}
Dennis, A.~S. and D.~J. Musil, 1973: Calculations of hailstone growth and
  trajectories in a simple cloud model, \textit{J.~Atmos. Sci.}, \textbf{30},
  278--288.

\bibitem[\protect\citeauthoryear{Khairoutdinov and Kogan}{Khairoutdinov and
  Kogan}{2000}]{khairoutdinov2000}
Khairoutdinov, M. and Y.~Kogan, 2000: A new cloud physics parameterization in a
  large-eddy simulation model of marine stratocumulus, \textit{Mon. Wea. Rev.},
  \textbf{128}, 229--243.

\bibitem[\protect\citeauthoryear{Nelson}{Nelson}{1983}]{nelson1983}
Nelson, S.~P., 1983: The influence of storm flow structure on hail growth,
  \textit{J.~Atmos. Sci.}, (40).

\bibitem[\protect\citeauthoryear{Noppel, Blahak, Beheng and Seifert}{Noppel
  et~al.}{2006}]{noppel2006b}
Noppel, H., U.~Blahak, K.~D. Beheng and A.~Seifert, A two-moment cloud
  microphysics scheme with two process-separated modes of graupel, 12. AMS
  Conference on Cloud Physics, 10. -- 14.7.2006, Madison, Wisconsin, available
  online: {http://ams.confex.com/ams/pdfpapers/113532.pdf}, 2006.

\bibitem[\protect\citeauthoryear{Pruppacher and Klett}{Pruppacher and
  Klett}{1997}]{pruppacher1997}
Pruppacher, H.~R. and J.~D. Klett, \textit{Microphysics of Clouds and
  Precipitation}, Kluwer Academic Publishers, Dordrecht, Boston, London, 1997,
  {2.} edition.

\bibitem[\protect\citeauthoryear{Segal and Khain}{Segal and
  Khain}{2006}]{segal2006a}
Segal, Y. and A.~Khain, 2006: Dependence of droplet concentration on aerosol
  conditions in different cloud types: Application to droplet concentration
  parameterization of aerosol conditions, \textit{J.~Geophys.~Res.},
  \textbf{111}, D15204, doi:10.1029/2005JD006561.

\bibitem[\protect\citeauthoryear{Seifert and Beheng}{Seifert and
  Beheng}{2006}]{seifert2006a}
Seifert, A. and K.~D. Beheng, 2006: A two-moment cloud microphysics
  parameterization for mixed-phase clouds. {P}art {I}: Model description,
  \textit{Meteorol. Atmos. Phys.}, \textbf{92}, 45--66.

\bibitem[\protect\citeauthoryear{Seifert, Khain, Pokrovsky and Beheng}{Seifert
  et~al.}{2006}]{seifert2006c}
Seifert, A., A.~Khain, A.~Pokrovsky and K.~D. Beheng, 2006: A comparison of
  spectral bin and two-moment bulk mixed-phase cloud microphysics,
  \textit{Atmos. Res.}, \textbf{80}, 46--66.

\bibitem[\protect\citeauthoryear{Young}{Young}{1993}]{young1993}
Young, K.~C., \textit{Microphysical Processes in Clouds}, Oxford University
  Press, 1993.

\end{thebibliography}
\bibliographystyle{uliams_eng}

\end{document}